\documentclass[11pt,danish]{article}
\usepackage{graphicx}
\usepackage{lineno}
\usepackage{xcolor}
\usepackage{alltt}
\usepackage{statmath}
\usepackage{natbib}
\usepackage{amsmath}
\usepackage[utf8]{inputenc}
\usepackage{amssymb}
\usepackage{amsthm}
 \usepackage{setspace}
\usepackage{amssymb}
\usepackage{epsf} 
\usepackage{graphicx}

\usepackage{booktabs}
\usepackage{alltt}
\usepackage{statmath}
\usepackage{natbib}
\usepackage{placeins}
\usepackage{amsmath}

\newtheorem{theorem}{Theorem}[section]
\newtheorem{lemma}{Lemma}[section]

\usepackage[utf8]{inputenc}
\usepackage{amssymb}
 \usepackage{setspace}
\usepackage{amssymb}
\usepackage{epsf} 
\usepackage{graphicx}
\newcommand{\cip}{\mbox{$\perp\!\!\!\perp$}}

\newcommand{\nothere}[1]{}

\newcommand{\bi}{\begin{itemize}}
\newcommand{\ei}{\end{itemize}}

\begin{document}

\begin{center}
{{\Large{\bf Assumption-lean omnibus tests for marginal and conditional treatment effects with survival outcomes\\}}}
\end{center}


{ \large
\begin{center}
Torben Martinussen  \\
Section of Biostatistics, Department of Public Health\\
University of Copenhagen \\
 $\mbox{ }$ \\
Pawe{\l} Morzywo{\l}ek  \\
Section of Biostatistics, Department of Public Health\\
Pioneer Centre for SMARTbiomed \\
University of Copenhagen \\
 $\mbox{ }$ \\
Stijn Vansteelandt \\
Department of Mathematics,
Computer Science and Statistics\\
 Ghent
University \\
\end{center}
}
\vspace{1cm}


\centerline{\sc Summary}
Testing for treatment effects with right-censored survival outcomes is commonly based on the log-rank test or Cox regression. These procedures are most effective under proportional hazards but may lose substantial power otherwise. Existing alternatives, such as weighted or combination log-rank tests, are generally designed for particular classes of departures from proportional hazards. We propose assumption-lean omnibus tests for detecting arbitrary treatment effects on survival outcomes without imposing parametric restrictions on the form of the treatment effect. 
The proposed tests target the null hypothesis that either the marginal or conditional counterfactual survival probabilities, given baseline covariates, are identical (almost surely) over the study period.
This is achieved by integrating squared treatment contrasts over time to prevent effects operating in opposite directions at different times from canceling upon integration.
The tests are constructed by inserting cross-fitted one-step estimators of the relevant treatment-effect contrasts into this integrated quadratic criterion, 
 thereby naturally accommodating flexible machine-learning estimators of the nuisance functions. Under either null hypothesis, the relevant treatment-effect contrast vanishes, resulting in degenerate first-order asymptotics for the corresponding quadratic statistic. This can be accommodated for the marginal hypothesis, which admits a direct test, but requires regularization for the conditional hypothesis, which we achieve through a reproducing kernel Hilbert space embedding. 
We exploit its second-order structure to identify the relevant degenerate kernel and characterize the limiting null distribution at the $n$-rate. 
This leads to practically implementable multiplier procedures for obtaining critical values.
Simulations show that the resulting procedures maintain the nominal type I error and have competitive or superior power across a wide range of alternatives.
\noindent

\section{Introduction}
    
    The standard procedures for testing the absence of a treatment effect with a right-censored failure time outcome are the ordinary log-rank test \citep{cox72,peto1972asymptotically} and Cox regression \citep{cox72}. The log-rank test is equivalent to the score test from a Cox model with treatment as the only covariate. In randomized trials, incorporating prognostic baseline covariates may further increase efficiency. \cite{lu2008improving} proposed a covariate-adjusted version of the log-rank test that exploits this fact (see also \cite{ye2023toward}).
 These procedures are particularly effective when the treatment effect is adequately described by a proportional hazards model. Treatment effects encountered in practice, however, may depart substantially from proportional hazards. Delayed effects, crossing hazards, and transient effects are important examples in which the hazard ratio varies over time. Although a Cox-based test of no treatment effect can remain valid under mild assumptions on the censoring mechanism even when the proportional hazards model is misspecified \citep{dirienzo2001effects,kong1997robust}, this robustness concerns control of the type I error rather than power against non-proportional alternatives. Indeed, the partial likelihood estimator then converges to a censoring-dependent weighted summary of the time-varying hazard ratio \citep{struthers1986misspecified,whitney2019comment}, and effects operating in opposite directions at different times may cancel. Consequently, both the ordinary log-rank test and the score test from a Cox model can have little power against scientifically relevant departures from the null, motivating procedures that are sensitive to more general forms of treatment effect.
To improve power under departures from proportional hazards, weighted log-rank tests and combination procedures have been proposed, including versatile tests based on combinations of weighted log-rank statistics \citep{lee1996some}, MaxCombo procedures \citep{roychoudhury2023robust}, and related combination tests \citep{ditzhaus2020more}. While these methods provide robustness against several classes of non-proportional hazards, they remain tailored to a finite collection of alternatives through a prespecified set of weight functions. In contrast, we develop assumption-lean omnibus tests, not tailored to particular patterns of treatment effects, for two related but distinct causal null hypotheses. 

Let $T^a$ denote the counterfactual failure time that would be observed under treatment level $a\in\{0,1\}$. The first null states that treatment has no effect on the marginal survival distribution in the target population,
$$
\Pr(T^1>t)=\Pr(T^0>t),
\qquad t\in[0,\tau],
$$
where $\tau<\infty$ denotes the relevant time horizon. The second states that treatment has no effect on survival within any covariate stratum,
$$
\Pr(T^1>t\mid L)=\Pr(T^0>t\mid L)
\quad\text{almost surely},
\qquad t\in[0,\tau],
$$
where $L$ is a vector of pre-treatment covariates.
The conditional null implies the marginal null, but the converse need not hold: heterogeneous treatment effects may cancel after averaging over the distribution of \(L\). Thus, the two hypotheses address complementary questions: 
whether treatment affects survival at the population level and whether it affects survival within any covariate-defined stratum.
 Under conditional exchangeability given $L$ (i.e., $T^a\cip A|L$ for $a=0,1$),
 together with consistency and positivity, the latter can equivalently be formulated as the absence of an association between treatment and survival conditional on $L$. 
 We develop procedures for testing both hypotheses using right-censored observational data without restricting how a potential treatment effect varies over time. The procedures therefore accommodate proportional hazards, change-point effects, and more general time-varying treatment effects. Our approach proceeds by first constructing cross-fitted, debiased estimators of the contrasts underlying the two null hypotheses and then inserting these estimators into integrated quadratic criteria. For the marginal hypothesis, the relevant contrast is the difference between the treatment-specific survival curves; for the conditional hypothesis, it is a regularized RKHS embedding of the covariate-specific treatment effect. 
These integrated quadratic criteria have the Cram\'er-von Mises
form: they aggregate squared deviations from the null hypothesis
over time. Here, the departures are defined through marginal
or conditional counterfactual survival contrasts, and their
estimation must account for confounding and right censoring.
Our contribution lies in developing this construction for the
two causal null hypotheses using semiparametric one-step
estimation, with theory accommodating cross-fitting and flexible
estimation of the nuisance functions.
The RKHS construction for the conditional hypothesis is related
to the kernel-based procedure of  \citet{Fernandez2023kernel}, which tests independence between
a survival time and a set of covariates, whereas our procedures
target marginal and conditional causal null hypotheses.
 See also \cite{morzywolek2025inference} for an RKHS-embedding approach in a non-survival setting.
The plug-in construction permits a comparatively simple cross-fitting scheme and naturally accommodates flexible machine-learning estimators of the nuisance functions. Under either null hypothesis, the underlying contrast vanishes, and the resulting quadratic statistic therefore has degenerate first-order asymptotics. Such degeneracy poses substantial theoretical challenges and has attracted renewed attention; see, for example, 
\citet{williamson2023general}, \citet{lundborg2024projected}, \citet{dukes2026nonparametric}, and \citet{hudson2026inference}. Rather than directly estimating the quadratic target by means of a second-order one-step expansion, we exploit its second-order structure to identify the relevant degenerate kernel and characterize the limiting null distribution at the $n$-rate. A multiplier bootstrap procedure based on this kernel provides a practically implementable approximation to the null distribution.

The remainder of the paper is organized as follows. Section \ref{marginal_test} develops the test of the marginal causal null.
Section 3 considers the stronger conditional causal null and develops an RKHS-embedding based procedure for detecting treatment effects within covariate strata. Section 4 evaluates the finite-sample performance of the proposed tests under proportional and non-proportional hazards and under both randomized and observational treatment assignment. Section 5 illustrates the methodology using data from the Veterans Administration Lung Cancer Trial and the Copenhagen Study Group for Liver Diseases. Section 6 concludes with a discussion.
Proofs and technical details are deferred to an Appendix.

\section{Assumption lean test for treatment effect}
\label{marginal_test}
\subsection{Preliminaries}

Let $T$ denote the failure time, $A\in\{0,1\}$ the treatment indicator, and $L\in\mathcal{L}$ a vector of baseline covariates. The failure time may be right-censored by $C$, yielding the observed data
$
O=(T^*=T\wedge C,\Delta=I(T\leq C),A,L).
$
We use $Z=(T,A,L)$ to denote the full data that would have been observed in the absence of censoring. Let
$
\pi(L)=P(A=1\mid L)
$
denote the propensity score and  $S(t\mid X)=P(T\geq t\mid X)$ for any $X$ denote the conditional survival function given $X$. The study period is $[0,\tau]$, where $\tau<\infty$.
Throughout, we assume that $L$ is a sufficient set of baseline covariates for identification of the causal treatment effect in the sense that $
T^a\cip A\mid L,\; a\in\{0,1\}
$. We additionally assume consistency, $T=T^A$ 
and treatment positivity,
$
0<\pi(L)<1
\quad\text{almost surely}.
$
To identify the relevant survival functions in the presence of right censoring, we further assume conditionally independent censoring,
$
T\cip C\mid(A,L).
$

\subsection{The marginal causal null}
\label{marginal_null}
We first consider the marginal causal null hypothesis
\begin{equation}
\label{marginal-null}
    \mathrm{H}_0^{\mathrm{m}}:
    \quad
    S_1(t)=S_0(t),
    \qquad t\in[0,\tau],
\end{equation}
where $S_a(t)=P(T^a\geq t), \; a=0,1.$
In the absence of censoring and under the identifying assumptions stated above, these counterfactual
survival functions are identified from the observational data by
$
    S_a(t)
    =
    E\{P(T\geq t\mid A=a,L)\}.
$
To motivate our test criterion, consider a hypothetical population in which treatment is assigned independently with probability $\pi\in(0,1)$, while the treatment-specific survival distributions are the counterfactual survival functions $S_1$ and $S_0$. Let $A^\pi$ be a random draw from the marginal distribution of $A$, independently of $L$, and $T^\pi=A^\pi T^{1}+(1-A^\pi)T^{0}$. Then the difference between the treatment prevalence in the risk set at time $t$ and that in the source population is
$$
\begin{aligned}
h_\pi(t)
=
E(A^\pi\mid T^\pi\geq t)-E(A^\pi)=
\frac{\pi(1-\pi)}
     {S^\pi(t)}
\{S_1(t)-S_0(t)\},
\end{aligned}
$$
where
$
S^\pi(t)=\pi S_1(t)+(1-\pi)S_0(t).
$
Consequently, provided that $S^\pi(t)>0$, the risk-set imbalance $h_\pi(t)$ vanishes if and only if the marginal counterfactual survival curves coincide.
This representation also provides a connection with the ordinary log-rank statistic. In a randomized study without censoring and with complete follow-up, the log-rank score aggregates the empirical risk-set imbalance linearly over the observed failure times. Since $h_\pi(t)$ is proportional to $S_1(t)-S_0(t)$, the log-rank statistic may equivalently be viewed as a particular linear, time-weighted aggregation of the difference between the two survival curves. Such linear aggregation may have low power when the treatment effect  on the survival risk difference changes direction over time, because positive and negative survival differences may cancel each other out.
This suggests using a quadratic rather than a linear measure of the underlying survival-curve contrast. We therefore consider
$$
\xi^{\mathrm{m}}(P)
=
\int_0^\tau
\{S_1(t)-S_0(t)\}^2 f_T(t)\,dt,
$$
where $f_T$ is used to weight the survival differences over the event-time distribution. The criterion is nonnegative and, under the appropriate support condition on $f_T$, equals zero if and only if
$
S_1(t)=S_0(t),
\; t\in[0,\tau].
$
By squaring the survival-curve difference before integrating, the proposed criterion avoids cancelation of treatment effects operating in opposite directions at different times. 
Let $\delta(t)=S_1(t)-S_0(t)$ and $g(A,L)=\frac{A}{\pi(L)}-\frac{1-A}{1-\pi(L)}.$ We can further write $\delta(t)=E\{\delta(t,L)\}$, where $\delta(t,L)=S(t|1,L)-S(t|0,L)$. The following theorem gives the efficient influence function corresponding to the estimand $\xi^{\mathrm{m}}(P)$.
To this end, define $G(t|A,L)=P(C>t|A,L)$, $\Lambda(t|A,L)=-\log\left\{S(t|A,L)\right\}$, $S(t)=P(T>t)$ and $\Lambda(t)=-\log\left\{S(t)\right\}$.
Also, let $M^{o}(t|A,L)$ denote  the observed data martingale at time $t$ (i.e., the counting process martingale corresponding to the observed data counting process $N(t)=I(T^*\leq t,\Delta=1)$ and the filtration generated by this counting process and $A,L$), and define
$$
\tilde M^{o}(t|A,L)=\int_0^t\frac{dM^{o}(u|A,L)}{S(u|A,L)G(u|A,L)}
$$
and $W(t|A,L)=S(t|A,L)\{1-\tilde M^{o}(t|A,L)\}$.
\begin{theorem}
\label{thm:eif}
Consider the nonparametric model for 
the observed data law $P$ of $O\equiv (T^*,\Delta,A,L)$, assuming that $C\cip T|A,L$ in the full data $(T,C,A,L)$.
The efficient influence functions corresponding to $\delta(t)$ and $S(t)$ are 
\begin{align}
D^*_{\delta(t)}(O,P)&\equiv 
   \label{EIF_delta}
v_t(O)=\delta(t,L)-\delta(t)-g(A,L)
    S(t|A,L)\tilde M^{o}(t|A,L),\\
  D^*_{S(t)}(O,P)&=W(t|A,L)-S(t),
\end{align}
respectively. Furthermore, the efficient influence function corresponding to $\xi^{\mathrm{m}}(P)$ is 
\begin{align}
\label{eif_estimand3}
D^*_{\xi^{\mathrm{m}}}(O,P)  = -\int_0^{\tau} \delta^2(t)dW(t|A,L)
    +2\int_0^{\tau}\delta(t)v_t(O)S(t)d\Lambda(t)-\xi^{\mathrm{m}}.
\end{align}
\end{theorem}
The proof is given in the Appendix.

Define $\tilde v_t(O)=v_t(O)+\delta(t)$.
As we are interested in testing  the null
$\mathrm{H}_0^{\mathrm{m}}$, we see that there is an obvious challenge as the EIF, $D^*_{\xi^{\mathrm{m}}}(O,P)$, is zero under the null, which shows that a corresponding one-step estimator $\hat \xi^{\mathrm{m}}$  has a degenerate (first order) limit distribution under the null.
 A way forward is  finding the second order influence function, which exists under the null and is  given by
 $$
 \ddot{\xi}^{\mathrm{m}}(O_1,O_2)=2\int_0^{\tau}v_t(O_1)v_t(O_2)S(t)d\Lambda(t)
 $$
This may be used to find the limit distribution of $n\hat\xi^{\mathrm{m}}$ under the null. 
However, we can take a more direct approach as we can express $\hat \xi^{\mathrm{m}}$ as a plug-in estimator as long as we use the efficient one-step estimators for $S(t)$ and $\delta(t)$ (based on their corresponding EIFs):
\begin{equation}
\label{one-step-est}
     S_n(t)=\mathbb{P}_n W_n(t|A,L),\quad 
\delta_n(t)=\mathbb{P}_n\tilde v_t^n(O).   
\end{equation}
 Subscripts and superscripts $n$ indicate that unknown quantities are replaced by estimates. With cross-fitting and flexible
machine learning estimators of the nuisance functions,  we obtain, under suitable
 convergence-rate and regularity conditions,
\begin{align*}
n^{1/2}\{S_n(t)-S(t)\}&=n^{-1/2}\sum_i D^*_{S(t)}(O_i,P)+o_p(1),\\
n^{1/2}\{\delta_n(t)-\delta(t)\}&=n^{-1/2}\sum_i D^*_{\delta(t)}(O_i,P)+o_p(1),    
\end{align*}
uniformly in $t\in[0,\tau]$. The corresponding second-order remainder terms are given in Lemma \ref{Remainder_terms} in the Appendix.
 Using the
 estimators given in \eqref{one-step-est} when constructing  $\hat\xi^{\mathrm{m}}$ leads us to the proposed 
(marginal Model Free)
test statistic 
\begin{equation}
  \label{mf-test}
\mbox{mMF-test}\equiv n\hat\xi^{\mathrm{m}}=n\int_0^{\tau}\delta_n^2(t)S_n(t)d\Lambda_n(t),  
\end{equation}
%
where $\Lambda_n(t)=-\log{ \{S_n(t)\} }$, see the Appendix for more details. 
The representation in \eqref{mf-test} simplifies the asymptotic analysis: $n\delta_n^2(t)=\{n^{1/2}\delta_n(t)\}^2$, and under the null $\delta(t)=0$. The behavior of the test statistic can therefore be derived from the asymptotically linear expansion of $n^{1/2}\{\delta_n(t)-\delta(t)\}$. Squaring this expansion and integrating over time yields a  $V$-statistic representation.
Specifically, let
$\mu(dt)=S(t)d\Lambda(t)$, and define the following
 $V$- and $U$-statistics:
$$
V_n^{\mathrm{m}}=\frac{1}{n^2}\sum_{i,j}\int_0^{\tau}v_t(O_i)v_t(O_j)\mu(dt),\quad U_n^{\mathrm{m}}=\frac{1}{n(n-1)}\sum_{i\neq j}\int_0^{\tau} v_t(O_i)v_t(O_j)\mu(dt),
$$
respectively. We have used superscript ${\mathrm{m}}$ to indicate that we consider the marginal causal null.
The following result gives the relevant null reference distribution of our proposed test statistic and how to sample from the corresponding limit distribution.

\begin{theorem}
\label{thm:asymp}
Assuming the conditions (M1)-(M5) given in the proof in the Appendix, the test statistic \eqref{mf-test} behaves asymptotically under the null, as 
$$
nV_n^{\mathrm{m}}=nU_n^{\mathrm{m}}+\rho^{\mathrm{m}}+o_p(1),
$$
where 
$
\rho^{\mathrm m}
=
E\left\{\int_0^\tau v_t(O)^2\mu(dt)\right\}.
$
Furthermore, we can sample from the limit distribution of $nU_n^{\mathrm{m}}$ with the $k$th draw
$$
\frac{1}{n}\sum_{i\neq j} B_i^{(k)}B_j^{(k)}\int_0^{\tau}v_t^n(O_i)v_t^n(O_j)\mu_n(dt)
$$
where $B_1^{(k)},\ldots B_n^{(k)}$ are i.i.d. standard normals with $k=1,\ldots ,K$.
\end{theorem}

The proof is given in the Appendix.

{\bf Remark 1.} The multiplier bootstrap approach in Theorem \ref{thm:asymp} fixes the data and repeatedly draws standard normals to get draws from the desired limit distribution, thus making it computationally efficient.

{\bf Remark 2.} If treatment is randomized, so that $A\cip L$ and
$\pi(L)=\pi$ is known, the treatment-mechanism component of the tangent
space in the unrestricted observational model consists of functions
of the form
$\{A-\pi\}d(L)$ for any function $d$.
The efficient influence function $D^*_{\delta(t)}(O,P)$ in \eqref{EIF_delta}
is orthogonal to all such directions. 

\nothere{    
    then $\delta(t)$ can be estimated more efficiently than by $\delta_n$: 
$$
\delta^*_n(t)\equiv \delta_n(t)-\mathbb{P}_n
\left \{(A-\pi_n)\delta^{\dagger}_n(t,L)\right \},
$$
where $\delta^{\dagger}(t,L)=(1-\pi)S(t|1,L)+\pi S(t|0,L)$, thus 
suggesting the randomization-adjusted model-free 
test statistic:
$$
\mbox{amMF-test}\equiv n\int_0^{\tau}{\delta^*_n}^2(t)\mu_n(dt).
$$
We can get its reference distribution as before using  $\delta^*_t(O_i,O_j)=v^*_t(O_i)v^*_t(O_j)$ where 
\begin{align*}
 v^*_t(O)=v_t(O)-(A-\pi)\delta^{\dagger}(t,L).
\end{align*} 
}

\section{Testing the conditional causal null}
\label{oMF}
We now turn to the stronger conditional causal null
$$
\mathrm{H}_0^{\mathrm{c}}:
\quad
S_1(t\mid L)=S_0(t\mid L)
\quad\text{almost surely for all }t\in[0,\tau].
$$
Unlike the marginal null, this hypothesis rules out treatment effects within strata of \(L\) and therefore cannot hold merely because heterogeneous treatment effects cancel upon marginalization. Under consistency, conditional exchangeability, and positivity,
$
S_a(t\mid L)=S(t\mid a,L),
$
so that \(\mathrm{H}_0^{\mathrm{c}}\) is identified from the observed-data distribution.
A conditional analogue of the risk-set imbalance used to motivate the
marginal criterion in Section~2 is
\[
\theta_t(L)
=
E(A\mid L)-E(A\mid T\geq t,L)
=
-\frac{\pi(L)\{1-\pi(L)\}}{S(t\mid L)}
\{S(t\mid 1,L)-S(t\mid 0,L)\}.
\]
For fixed \(L\), \(\theta_t(L)\) measures the difference between the
 prevalence of treatment in that covariate stratum and the prevalence of treatment
 among individuals in the same stratum who remain at risk at
time \(t\). Under the usual positivity and support conditions,
\[
\mathrm{H}_0^{\mathrm{c}}
\quad\Longleftrightarrow\quad
\theta_t(L)=0
\quad\text{almost surely for every }t\in[0,\tau].
\]
A natural integrated quadratic measure of departure from the conditional null is
therefore
\[
\xi^{\mathrm{c}}(P)
=
E\left\{
\int_0^\tau
\theta_t^2(L)
f_{T}(t)\,dt\right\}
\]
This criterion is nonnegative and, under the stated conditions, equals
zero if and only if \(\mathrm{H}_0^{\mathrm{c}}\) holds. Notice that the
marginal criterion in Section~2 is formulated directly in terms of the
difference between the counterfactual survival curves, whereas
\(\xi^{\mathrm{c}}(P)\) is based on a propensity- and risk-set-weighted
version of the corresponding conditional survival contrast. The two
criteria therefore characterize their respective null hypotheses but
weight departures from these hypotheses differently.
Although \(\xi^{\mathrm{c}}(P)\) provides a natural population measure of
departure from the conditional null, it is inconvenient as a basis for
inference. In particular, while its efficient influence function is also zero under $H_0^c$, its second-order expansion no longer offers a way out as it involves a
Dirac-type term that effectively requires two observations to have the
same value of \(L\). Direct stratification may be feasible when \(L\)
consists of a small number of categorical covariates, but this
construction is not directly applicable when \(L\) contains continuous
or high-dimensional components. 
 We therefore regularize the problem by embedding $\theta_t$ into a reproducing kernel Hilbert space (RKHS).
Let
$
K:\mathcal L\times\mathcal L\rightarrow\mathbb R
$
be a symmetric, continuous, positive semi-definite kernel with associated RKHS $\mathcal H$. For each $t$, define the kernel embedding
$
\theta_t^K(l)
=E\{K(\cdot,L)\theta_t(L)\}
$
which averages $\theta_t(\cdot)$ in a neighbourhood of $L=l$.
Since $\theta_t^K\in\mathcal H$, its RKHS norm is well defined. Specifically,
$
\|\theta_t^K\|_{\mathcal H}^2
=
\left\langle
\theta_t^K,\theta_t^K
\right\rangle_{\mathcal H},
$
where $\langle\cdot,\cdot\rangle_{\mathcal H}$ denotes the inner product on $\mathcal H$.
By some algebra (see Appendix), it follows that $\theta_t^K(\cdot)$ has efficient influence function
$$
D^*_{\theta_t^K(\cdot)}(O,P)=\beta^{o}_t(O)K(\cdot,L)-\theta_t^K(\cdot),
$$
where $\beta^{o}_t(O)=\alpha^{o}_t(O)+\theta_t(L)$
with 
$$
\alpha^{o}_t(O)=A-E(A|L)-\frac{S(t|A,L)}{S(t|L)}\{1-\tilde M^{o}(t|A,L)\}\{A-E(A|T>t,L)\}.
$$
Hence, the one-step estimator of $\theta_t^K(\cdot)$ is 
$ \hat \theta_t^K(\cdot)=\mathbb{P}_n\{\beta^{o}_{tn}(O)K(\cdot,L)\}$. 
Similarly to the development in Section \ref{marginal_null},
this motivates the following model-free test statistic to test the conditional null:
\begin{align}
\label{cMF-test}
 \mbox{cMF}&\equiv n\int_0^\tau
\|
\hat \theta_t^K
\|_{\mathcal H}^2
 S_n(t)\,d\Lambda_n(t)\\
 &=n^{-1}\sum_{i,j}K(L_i,L_j)\int_0^{\tau}
\beta^{o}_{tn}(O_i)\beta^{o}_{tn}(O_j) S_n(t)\,d\Lambda_n(t).
\nonumber
\end{align}
The test-statistic can also be motivated using the one-step estimator corresponding to the estimand 
$$
\psi
=\int_0^\tau\|
\theta_t^K\|_{\mathcal H}^2S(t)\,d\Lambda(t),
$$
see Remark 3 below.
Assume that the kernel embedding is injective on finite signed
measures, as is the case for the Gaussian kernel. Then
\[
\theta_t^K=0
\quad\Longleftrightarrow\quad
\theta_t(L)=0 \quad \text{almost surely}.
\]
Under the stated assumptions, injectivity of the embedding implies
that $\psi(P)=0$ if and only if $\mathrm{H}_0^{\mathrm{c}}$ holds.
Define
$$
H(O_1,O_2)=\int_0^{\tau} K(L_1,L_2)\alpha_t^{o}(O_1)\alpha_t^{o}(O_2)S(t)d\Lambda(t)
$$
representing the oracle analog  of  $\mbox{cMF}$ under the null hypothesis, 
and define the corresponding $V$-statistic and $U$-statistic:
$$
V_n=\frac{1}{n^2}\sum_{i,j}
H(O_i,O_j),\quad
U_n=\frac{1}{n(n-1)}\sum_{i\neq j}H(O_i,O_j),
$$
respectively. The reference distribution of the proposed test statistic is, under the null, given in the following theorem.

\begin{theorem}
\label{thm_NR:asymp}
Assuming conditions (C1)-(C6) stated in the proof
in the Appendix, the test statistic 
 cMF behaves asymptotically, under the null, as 
$$
nU_n+\rho+o_p(1)
$$
where $\rho$ is the limit in probability of $n(V_n-U_n)$.
 Furthermore, we can sample from the limit distribution of $nU_n$ with the $k$th draw
$$
U_n^k=\frac{1}{n}\sum_{i\neq j} B_i^{(k)}B_j^{(k)}H_n(O_i,O_j),
$$
where $B_1^{(k)},\ldots B_n^{(k)}$ are i.i.d. standard normals with $k=1,\ldots ,K$.
\end{theorem}
{\bf Remark 3.} The above test-statistic and corresponding results are  alternatively obtained by targeting the estimand $\psi$ directly:
\begin{align*}
  \psi
&=
\int_0^\tau
\left\{
\iint
\theta_t(l_1)
\theta_t(l_2)
K(l_1,l_2)
f_L(l_1)
f_L(l_2)
\,dl_1\,dl_2
\right\}
S(t)\,d\Lambda(t),
\end{align*}
where we have used 
the reproducing property
$
\left\langle
K(\cdot,l_1),K(\cdot,l_2)
\right\rangle_{\mathcal H}
=
K(l_1,l_2).
$
The corresponding EIF is (see the Appendix for more details)
$$
D^*_{\psi}(O,P)=-\int_0^{\tau}\|
\theta_t^K\|_{\mathcal H}^2dW(t|A,L)-\psi+2\int_0^{\tau}\left\{\theta_t^K(L)\beta_t^{o}(O)-\|
\theta_t^K\|_{\mathcal H}^2\right\}S(t)d\Lambda(t),
$$
which, under the null,  is zero (as expected).  
The second order  derivative is (under the null)
$$
\ddot\psi(O_1,O_2)=2\int_0^{\tau} K(L_1,L_2)\alpha_t^{o}(O_1)\alpha_t^{o}(O_2)S(t)d\Lambda(t)
$$
leading to a similar development as proposed using the cMF test-statistic. Also, the right-hand side of \eqref{cMF-test} can be shown to be $n\hat\psi+o_P(1)$, where  $\hat\psi$ denotes the one-step estimator of $\psi$ using the one-step estimator of $\theta_t^K(\cdot)$.

The estimand $\xi^{\mathrm{c}}(P)$ averages quadratic measures of departure from the conditional null with respect to to the marginal event time distribution. Arguably, the data carry more information about the following analogous estimand  
$$
\tilde \xi^{c}(P)=E\left [\int_0^{\tau}\theta_t^2(L)f_{T|L}(t|L)\, dt\right ],
$$
which averages with respect to the conditional event time distribution. 
In the Supplementary Materials, we show how this estimand can be regularized and develop a corresponding estimator similarly to the above development. In the next section, we investigate its performance, referring to it as the cMF-$f_{T\mid L}$ test. We did not see any noticeable difference in performance between this test and the cMF-test.

\section{Simulations}
We conducted four simulation studies to evaluate the finite-sample
performance of the proposed procedures. Scenarios 1 and 2 consider
proportional hazards under randomized and observational treatment
assignment, respectively. Scenario 3 considers a time-varying treatment
effect generated by a change-point model. Scenario 4 considers
qualitative treatment-effect heterogeneity constructed so that the
marginal causal null hypothesis holds while the conditional causal null
hypothesis does not.

We generated a five-dimensional baseline covariate vector 
 $L$ from a mean-zero multivariate normal distribution with unit variance and Toeplitz covariance matrix with correlations $1, 0.8, 0.6, 0.4, 0.2$. 
 We further defined  $U_1=-\sqrt{\left|L_1 L_2\right|}- \sqrt{\left|L_{5}\right|}+ \cos L_3- \cos L_3 \cos L_4$,
 $U_2=-
\sqrt{\left|L_1 L_5\right|}- \sqrt{\left|L_{4}\right|}+ \cos L_3- \cos L_2 \cos L_3$.
We generated the treatment assignment variable   $A$  from the conditional distribution 
$\pi(L)=P(A=1|L)=\mbox{expit}\{-\mu U_1\}$ 
where $\mu$ controls the strength of confounding.
Given $A$ and $L$, we generated the survival time in a first scenario  using 
$$\lambda(t|A,L)=\frac{\sqrt{t}}{20}\exp \bigl(\beta_A A-\gamma U_1\bigr)$$
with three settings: $(\beta_A,\gamma)\in \{(0,1),(0.3,0),(0.3,1)\}$ 
corresponding to a proportional hazards setting with (i) no treatment effect but prognostic  covariates, (ii) treatment effect without prognostic covariates,  and  (iii) both treatment and covariate effects.
 For this scenario we first took $\mu=0$ (treatment is randomized, Scenario 1).
We next set \(\mu=0.3\), corresponding to an observational study in which
 treatment assignment depends on the observed covariates (Scenario 2). 
We took $\gamma=1$ so that  \(U_1\) also affects the failure-time distribution, 
 thereby inducing confounding. We first set \(\beta_A=0\), so that treatment 
 has no causal effect and both the marginal and conditional causal null 
 hypotheses hold. Nevertheless, treatment and survival are associated in the 
 observed data through their common dependence on \(U_1\). Adjustment using a 
 Cox model containing only linear main effects of the observed covariates may give rise to model misspecification bias, however, because \(U_1\) is a nonlinear function of \(L\). 
 This setting therefore examines whether the proposed procedures retain their nominal level 
 when treatment assignment is nonrandomized and confounding must be addressed flexibly. We 
 additionally consider \(\beta_A=0.3\) to examine the power of the proposed procedures against 
 a proportional-hazards alternative under the same observational treatment-assignment mechanism.
Censoring was imposed using   $\;\lambda_C(t|A,L)=\frac{3\sqrt{t}}{200}\exp \bigl( A/2- \omega_UU_2\bigr)$, where we varied    $\omega_U$.

We also considered  a scenario corresponding to a change point setting (Scenario 3) 
$$
\lambda(t|A,L)=\lambda_0\exp{[A\{0.5I(t<t_0)-I(t\geq t_0)\}+0.3U_1]}
$$
with change point $t_0=1$ and $\lambda_0=0.2$.
Censoring was imposed according to $\;\lambda_C(t|A,L)=\frac{3\sqrt{t}}{200}\exp \bigl( \omega_A A- U_2/4\bigr)$. We varied $\omega_A$ to impose different censoring patterns in the two treatment groups. 
We only considered the randomized treatment setting for scenario 3.
Finally, we considered a setting with qualitative treatment-effect
heterogeneity (Scenario 4). Treatment was randomized with probability \(0.5\), and
the conditional failure-time hazard was
\[
    \lambda(t\mid A,L)
    =
    \frac{\sqrt{t}}{20}
    \exp\left\{
        \rho(1-2A)L_1
    \right\}
\]
with $\rho=0.4$.
The conditional hazard ratio is therefore
$
    \exp(-2\rho L_1),
$
so that treatment is beneficial for individuals with \(L_1>0\) and
harmful for individuals with \(L_1<0\). Since
\(L_1\stackrel{d}{=}-L_1\), the treatment-specific marginal survival
curves satisfy
$
    S_1(t)=S_0(t)
$
for every \(t\), even though
$
    S_1(t\mid L)\neq S_0(t\mid L)
$
for almost every \(L\). This scenario therefore satisfies the marginal
causal null hypothesis but violates the conditional causal null
hypothesis. For all scenarios we further imposed administrative censoring  at time \(7.2\), and
the analysis horizon was \(\tau=6.9\).

For all settings, we tested treatment effect using the log-rank test, the Lu and Tsiatis test \citep{lu2008improving},
the Wald test based on a Cox proportional hazards model including main effects of $A$ and $L$, the mMF-test, the cMF-test and  the cMF-$f_{T\mid L}$ test. 
The conditional survival functions for the failure and 
censoring times were estimated using Super Learner, as implemented in the
 \texttt{survSuperLearner} package \citep{westling2024inference}, 
 with a library comprising Cox proportional hazards regression (\texttt{survSL.coxph}), 
 log-logistic regression (\texttt{survSL.loglogreg}), 
 and random survival forests (\texttt{survSL.rfsrc}). 
 The propensity score was estimated using a Super Learner library comprising
  logistic regression (\texttt{SL.glm}), penalized logistic regression (\texttt{SL.glmnet}), 
  and a neural network (\texttt{SL.nnet}). All nuisance functions were estimated 
  using five-fold cross-fitting.
For the RKHS-procedure (cMF-tests), we used the Gaussian kernel
and selected the bandwidth parameter  based on the median heuristic \citep{garreau2017large}. For the multiplier procedure we took $K=5000$.

\begin{table}[t]
\centering
\caption{Empirical rejection probabilities under proportional hazards corresponding to scenarios 1 and 2.}
\label{tab:ph-simulations}

\textbf{A: Randomized treatment assignment}

\medskip
\begin{tabular}{lccc}
\toprule
Test
& $(0,1,1/4)$
& $(0.3,0,0)$
& $(0.3,1,1/4)$\\
\midrule
Cox log-rank          & 0.057 & 0.55 & 0.44\\
Lu-Tsiatis           & 0.057 & 0.58 & 0.48\\
Cox mult.\ $\sim A,L$ & 0.055 & 0.55 & 0.45\\
mMF                   & 0.051 & 0.46 & 0.42\\
cMF                   & 0.059 & 0.45 & 0.42\\
cMF-$f_{T\mid L}$     & 0.065 & 0.46 & 0.42\\
\bottomrule
\end{tabular}

\bigskip

\textbf{B: Observational treatment assignment}

\medskip
\begin{tabular}{lccc}
\toprule
Test & $(0,400)$ & $(0,600)$& (0.3,400)\\
\midrule
Cox log-rank          & 0.093 & 0.124& -\\
Lu-Tsiatis           & 0.094 & 0.130& -\\
Cox mult.\ $\sim A,L$ & 0.090 & 0.117& -\\
mMF                   & 0.055 & 0.050&0.47\\
cMF                   & 0.057 & 0.045&0.45\\
cMF-$f_{T\mid L}$     & 0.054 & 0.051&0.45\\
\bottomrule
\end{tabular}

\medskip
\begin{minipage}{0.94\textwidth}
\footnotesize
In panel A (scenario 1), the columns correspond to
$(\beta_A,\gamma,\omega_U)$ and sample size was $n=400$.
In panel B (scenario 2), the columns correspond to
$(\beta_A,n)$.
Treatment assignment depends on the baseline covariates, and we took $\omega_U=0$. The rejection probabilities of the first three tests are not shown when $\beta_A=0.3$ as these tests do not have correct level under the null.
Each entry is based on 1000 simulation replicates.
\end{minipage}
\label{tab:simp_ran}
\end{table} 

\nothere{
\begin{center}
 {\small
\begin{table}
\begin{tabular}{l l   l l l c c c }
&&&Test  & \multicolumn{4}{c}{Scenario 1: Proportional hazard}
 \\
 \hline
&&& &  $(\beta_A,\gamma,\omega_U)$ & $(0,1,\frac{1}{4}$) & $(0.3,0,0)$ & $(0.3,1,\frac{1}{4})$ \\
&&& &  & & & \\
&&&Cox log-rank&& 0.049& 0.49& 0.44\\
&&&Lu-Tsiatis&& 0.053 &0.51& 0.47\\
&&&Cox mult $\sim\, A, L$ && 0.052&0.50& 0.45 \\
&&&mMF&&0.050&0.44 & 0.42\\ 
&&&cMF&&0.053&0.43  & 0.42\\ 
&&&cMF-$f_{T\mid L}$&&0.054&0.43  & 0.41\\ 
 \hline 
\\
\end{tabular}
\caption{Size of the different tests.  The DGP is a proportional hazard using $A$ and $U_1$.  Randomized treatment allocation with sample size of 400.
Each entry is based on 1000 replicates.}
\label{tab:simp_ran}
\end{table}
}   
\end{center}
}

The results for the proportional hazards setting  are given in Table \ref{tab:simp_ran}.
\nothere{\begin{center}
 {\small
\begin{table}[h!]
\begin{tabular}{l l   l l l c c c }
&&&Test  & \multicolumn{4}{c}{Scenario 2: Proportional hazard and observational study}
 \\
 \midrule
&&& &  $(\beta_A,\gamma,n)$ & $(0,1,400)$ & $(0,1,800)$ & $(0.3,1,400)$ \\
&&& &  & & & \\
&&&Cox log-rank&& 0.11& 0.17&0.80\\
&&&Lu-Tsiatis&& 0.13 &0.18& 0.83\\
&&&Cox mult $\sim\, A, L$ && 0.11&0.17& 0.71 \\
&&&oMF&&0.056&0.053  & 0.61\\ 
\bottomrule
\\
\end{tabular}
\caption{Size of the different tests.  The DGP is a proportional hazard using $A$ and $U_1$. Treatment allocation depends on covariates via $U_3$.
For the censoring we took $\omega_U=0$. Each entry is based on 2000 replicates.}
\label{tab:simp_obs}
\end{table}
}   
\end{center}
}
Panel A  reports the results under randomized treatment assignment. 
Under the null hypothesis, 
shown in the first column, all procedures have rejection probabilities close 
to the nominal level. 
 Under the proportional-hazards alternatives, the log-rank, the Cox-model with main effects of $A$ and $L$, and the Lu-Tsiatis \citep{lu2008improving} test have the highest rejection probabilities and exhibit broadly comparable power.
The proposed omnibus procedures have slightly lower power
 under these proportional-hazards alternatives because they are 
 not specifically directed towards this particular form of treatment effect. 
 Nevertheless, their power remains reasonably close to that of the procedures 
 tailored to proportional-hazards alternatives, indicating that the broader sensitivity of 
 the proposed tests is achieved at only a modest loss of power in this setting.

Panel B of Table~\ref{tab:simp_ran} reports the results under nonrandomized treatment assignment. 
Although treatment has no causal effect when \(\beta_A=0\), treatment and survival are associated in 
the observed data because \(U_1\) affects both treatment assignment and the failure-time distribution. 
Consequently, the log-rank and Lu-Tsiatis tests, neither of which adjusts for confounding in this setting,
 reject the causal null hypothesis too frequently. The Cox test based on linear main effects of \(L\) 
 is also invalid because its working model does not adequately capture the nonlinear effect of $L$ (via \(U_1\)). 
Its rejection probability increases from \(0.09\) at \(n=400\) to \(0.12\) at \(n=600\), 
providing no indication that the size distortion diminishes with increasing sample size. 
In contrast, all three proposed procedures have rejection probabilities close to the 
nominal level at both sample sizes.
To examine power under observational treatment assignment, we additionally considered
the alternative \(\beta_A=0.3\), reported in the far-right column of Panel B. 
Because the competing procedures do not control the type I error in this setting, 
their rejection probabilities under the alternative are not reported. At \(n=400\), 
the empirical powers of mMF, cMF, and cMF-\(f_{T\mid L}\) are \(0.47\), \(0.45\), and \(0.45\), 
respectively. Thus, the proposed procedures exhibit nontrivial power while maintaining valid 
type I error control under the observational treatment-assignment mechanism.

\begin{center}
 {\small
\begin{table}[!htbp]
\begin{tabular}{l l   l l l c c c c }
&&&Test  & \multicolumn{5}{c}{Change point setting}
 \\\hline
&&&$( \omega_A,n)$ &   & $(-1,400)$ & $(0,400)$ & $(1,600)$ &$(2,600)$\\
&&&Censoring \% &  & 45& 47& 51&56\\
&&&Censoring \% (gr 0/1)&  & (41/49) & (40/54) & (40/62)&(36/70)\\
&&& &  & & & &\\
&&&Cox log-rank&&0.75& 0.63 & 0.44& 0.04\\
&&&Lu-Tsiatis (LT)&& 0.79 &0.63& 0.32&0.15\\
&&&mMF&& 0.94& 0.94 &0.96&0.56\\ 
&&&cMF&& 0.93 & 0.89&0.93&0.48\\ 
&&&cMF-$f_{T\mid L}$&& 0.92 & 0.88&0.93&0.51\\ 
\bottomrule
\\
\end{tabular}
\label{tab:changepoint}
\caption{Empirical rejection probabilities under  change point scenario. 
Each entry is based on 1000 replicates.}
\end{table} 
}
\end{center}


Table 2 reports the results under the change-point alternative. The columns represent different censoring patterns and, as indicated in the table, different sample sizes. Comparisons should therefore be made
between procedures within each column rather than across columns. The log-rank and Lu-Tsiatis procedures lose substantial power in settings where treatment effects in opposite directions occur during different
parts of follow-up. This is particularly pronounced in the final column. The proposed procedures are less affected by this cancellation
and retain substantially greater power. Among the proposed tests, mMF has the highest rejection probability in the most challenging setting, although the three procedures perform similarly in the remaining settings.

\FloatBarrier

\begin{table}[!htbp]
\centering

\label{tab:interaction}
\begin{tabular}{lcc}
\toprule
Test & $n=400$ & $n=600$\\
\midrule
Cox log-rank          & 0.047 & 0.032\\
Lu--Tsiatis           & 0.052 & 0.038\\
Cox mult.\ $\sim A,L$ & 0.054 & 0.036\\
mMF                   & 0.041 & 0.042\\
cMF                   & 0.624 & 0.868\\
cMF-$f_{T\mid L}$     & 0.596 & 0.861\\
\bottomrule
\end{tabular}
\bigskip

\caption{Empirical rejection probabilities under qualitative
treatment-effect heterogeneity. The marginal causal null hypothesis
holds, whereas the conditional causal null hypothesis does not. Each entry is based on 1000 simulation
replicates.}
\end{table}

Table 3 reports the results under qualitative
treatment-effect heterogeneity. In this setting, treatment is beneficial
for individuals with positive values of \(L_1\) and harmful for
individuals with negative values of \(L_1\). These opposing effects
cancel after marginalizing over \(L_1\), so that the marginal causal
null hypothesis holds exactly. Accordingly, the mMF test and the
standard marginal procedures have rejection probabilities close to the
nominal level.
In contrast, the conditional causal null hypothesis is false. Both
conditional procedures detect this treatment-effect heterogeneity, with
rejection probabilities of \(0.624\) and \(0.596\), respectively, at
\(n=400\), increasing to \(0.868\) and \(0.861\) at \(n=600\). The
results illustrate that the absence of a marginal treatment effect does
not imply the absence of treatment effects within covariate strata, and
provide a setting in which the conditional procedures reveal effects
that are necessarily invisible to a valid test of the marginal null
hypothesis.
\FloatBarrier

\section{Application to real data}

\subsection{Veterans data}
\begin{figure}
\includegraphics[scale=0.46]{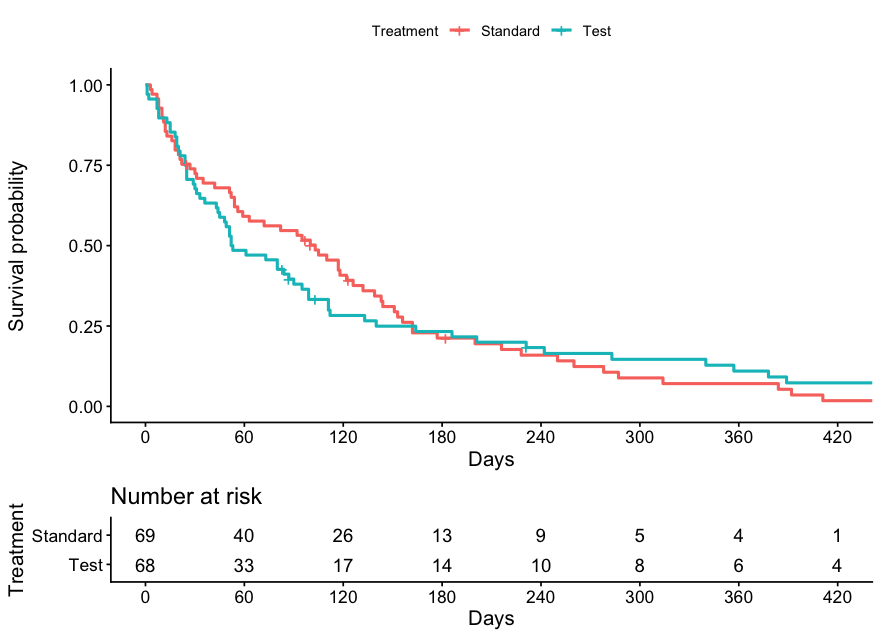}
\caption{Veteran Data. Kaplan-Meier curves along with number at risk.}
\label{fig:Veteran_KM}
\end{figure}

We first  use the Veterans Administration Lung Cancer Trial data, available in the R package {\tt survival}, to illustrate the proposed testing procedure. These data arise from a randomized clinical trial comparing two treatment regimens for advanced lung cancer and are often used as a benchmark in the survival analysis literature. The dataset  contains 137 patients together with survival times, censoring indicators, treatment assignment, and several clinically relevant baseline covariates, including performance status (Karnofsky score), tumor cell type, age, prior therapy, and time from diagnosis.
We use these data solely to illustrate the proposed methodology. Since the true treatment effect is unknown, the example is not intended to compare the validity of competing testing procedures but rather to demonstrate their application in a well-known survival dataset. 
The Kaplan-Meier curves along with number at risk are shown in Figure \ref{fig:Veteran_KM}.

We took $\tau$ equal to 420 days to ensure that patients remained at risk in both groups and, as an illustration, used the Karnofsky score and age as predictive covariates $L$. 
For the cMF test, we used a Gaussian kernel, with the bandwidth parameter selected 
using the median heuristic. We then tested the null hypothesis of no treatment effect.
The standard log-rank test, the Lu and Tsiatis procedure, the Cox regression model (using $L$), the mMF-test and the cMF-test  resulted in the following p-values: 
0.84, 0.93, 0.26, 0.14 and 0.08, respectively. As expected, the log-rank test is non-significant as we are in a situation with crossing Kaplan-Meier curves. This is also the case for the other procedures, although the cMF-test is not far from being significant at the usual 5\% level.

\subsection{Liver cirrhosis data}

To illustrate the conditional testing procedures developed in
Section \ref{oMF}, we consider data from the CSL1 study conducted by the
Copenhagen Study Group for Liver Diseases \citep{schlichting:1983}.
The study was a double-blind randomized clinical trial comparing
prednisone with placebo in patients with liver cirrhosis. A total of
472 patients with histologically verified liver cirrhosis were included.
Our objective is to investigate whether prednisone affects survival.
For the conditional analysis, we included age and indicators of ascites
and inflammation of the hepatic connective tissue as baseline
covariates. Ascites was coded as absent versus mild to marked, and
inflammation was coded as absent versus mild to severe.

\begin{figure}
\includegraphics[scale=0.45]{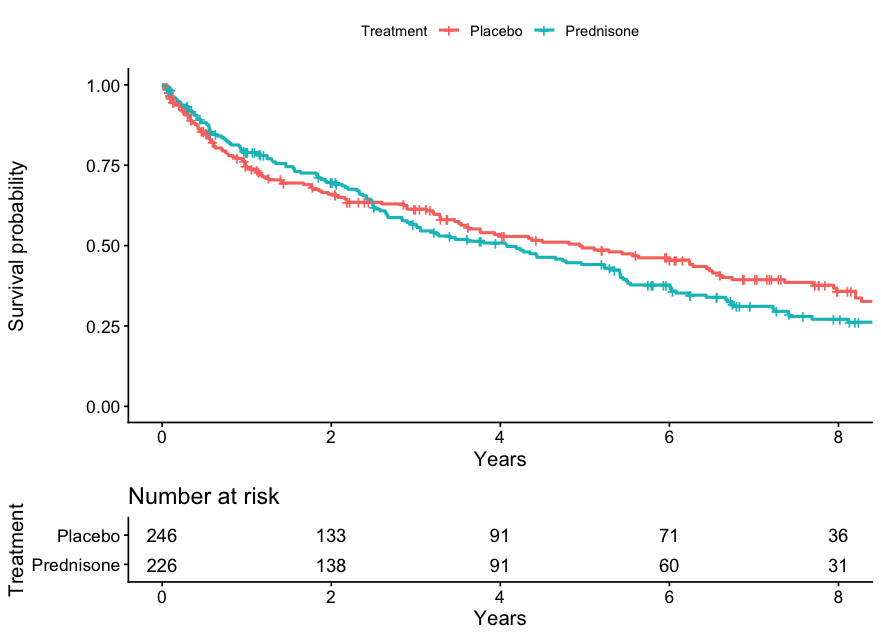}
\caption{Liver cirrhosis data. Kaplan-Meier curves along with number at risk.}
\label{fig:CSL-KM}
\end{figure}

We set the analysis horizon to $\tau=8$ years, at which time patients
remained at risk in both treatment groups. 
For the cMF test, we used a product kernel combining a Gaussian
kernel for the continuous covariate, age, with discrete kernels for
the two categorical covariates. The bandwidth of the Gaussian
component was selected using the median heuristic.
The log-rank test, the
covariate-adjusted procedure of \citet{lu2008improving}, Cox regression
including the baseline covariates, the mMF test, and the cMF test yielded
$p$-values of $0.25$, $0.16$, $0.58$, $0.31$, and $0.02$, respectively.

Thus, neither the standard procedures nor the mMF test provide evidence
of a marginal treatment effect. This is consistent with the substantial
overlap between the treatment-specific Kaplan-Meier curves in
Figure \ref{fig:CSL-KM}. In contrast, the cMF test provides evidence against the
conditional causal null hypothesis. The apparent discrepancy is not
contradictory: the mMF and cMF procedures address different hypotheses.
The result suggests that the effect of prednisone may vary across
covariate-defined patient strata, with effects in different directions
or of different magnitudes cancelling after averaging over the
covariate distribution. This is precisely the type of alternative that
the cMF procedure is designed to detect and illustrates why the absence
of a marginal treatment effect does not imply the absence of treatment
effects within patient subgroups.

\begin{figure}
\includegraphics[scale=0.38]{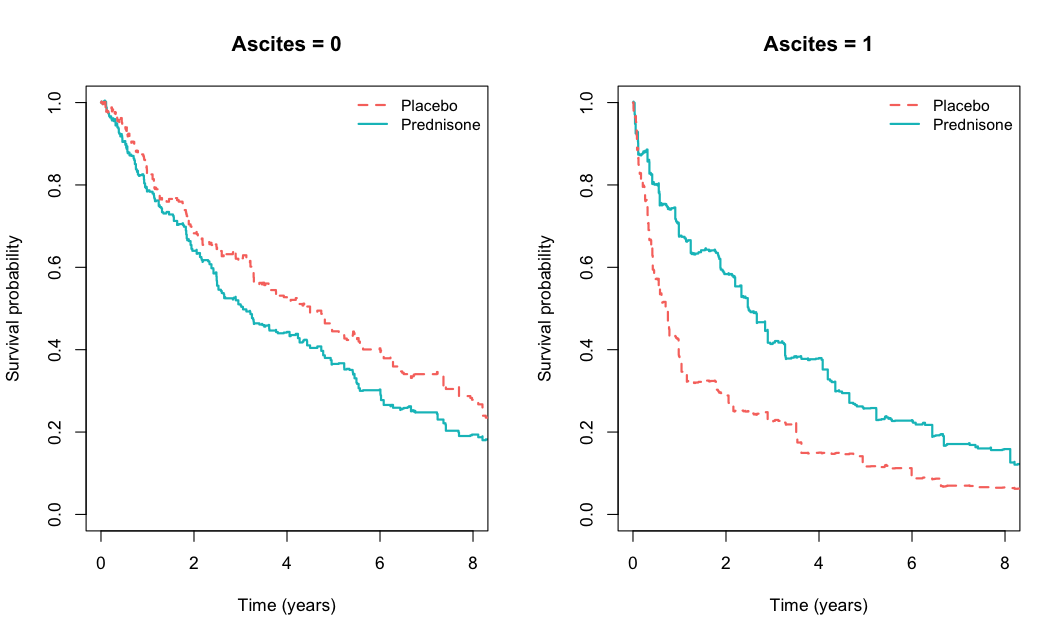}
\caption{Liver cirrhosis data. Kaplan-Meier curves by ascites status.}
\label{fig:CSL-KM-het}
\end{figure}

To explore the source of the conditional association, Figure
\ref{fig:CSL-KM-het} displays
Kaplan-Meier curves stratified by ascites status. The treatment-specific
survival patterns appear to differ between the two ascites strata,
suggesting that ascites may modify the effect of prednisone. This
interpretation should be regarded as exploratory, however, since the
cMF test is an omnibus test of the conditional null hypothesis and does
not by itself identify the covariate responsible for the detected
heterogeneity.

\section{Concluding remarks}

We have developed assumption-lean omnibus procedures for testing two complementary causal null hypotheses with right-censored survival data. The marginal procedure tests whether treatment affects survival in the target population, whereas the conditional procedures test whether treatment affects survival within any covariate stratum. The distinction
is important: treatment effects may be present within covariate strata but cancel after averaging over the covariate distribution, so that the marginal null hypothesis holds even though the conditional null hypothesis does not.

The proposed procedures are not designed to optimize power against a particular alternative. Tests directed towards specific departures from the null, such as the log-rank test under proportional hazards, may be more powerful when those departures are correctly anticipated, but can be insensitive to more general treatment-effect patterns. Our procedures instead aggregate squared departures from the respective
null hypotheses. For the marginal test, this avoids cancellation of effects operating in opposite directions at different times. For the conditional tests, the RKHS embedding additionally prevents effects in different covariate strata from cancelling after marginalization.

The tests impose no parametric restriction on how the treatment effect varies over time or across baseline covariates and allow the required nuisance functions to be estimated using flexible machine-learning methods. They can be applied under both randomized and observational treatment assignment, provided that the relevant causal identification, positivity, and censoring assumptions hold. The simulation studies indicate that the procedures maintain the nominal level while retaining power under proportional hazards, change-point alternatives, and qualitative treatment-effect heterogeneity. The data application further illustrates how the conditional procedure can reveal evidence of treatment-effect heterogeneity even when neither the standard procedures nor the marginal test detect an overall treatment effect.

\section*{Acknowledgements}
Pawe{\l} Morzywo{\l}ek 
 was supported through the Pioneer Center for Statistical and computational Methods for Advanced Research to Transform Biomedicine (SMARTbiomed), DNRF grant number P4.

\nothere{\section*{Declaration of the use of generative AI and AI-assisted technologies}

During the preparation of this work, the author(s) used ChatGPT 6.1 
in order to refine the language and to help explore proof strategies
and review intermediate arguments.
After using this tool/service the author(s) reviewed and edited the content as necessary and take(s) full responsibility for the content of the publication.
}

\bibliographystyle{biometrika}
\bibliography{references}

\clearpage

\pagenumbering{arabic}  
\pagestyle{headings}
$\mbox{}$

\section*{Appendix}


\par\medskip
\noindent {\it Proof of Theorem~\ref{thm:eif}}

We repeatedly use the tips and tricks of \cite{kennedy2022semiparametric} and consider first the full data case (without censoring). Because $S(t)=E\{S(t|A,L)\}$ we get that the corresponding full data EIF is  
\begin{align*}
    D^*_{S(t)}(Z,P)&=S(t|A,L)-S(t)+\{I(T>t)-S(t|A,L)\}\\
    &=S(t|A,L)-S(t)-S(t|A,L)\int_0^t\frac{dM(u|A,L)}{S(u|A,L)},
\end{align*}
where $dM(u|A,L)$ denotes the (increment) full data counting process martingale given $A$ and $L$. Under the given assumptions, to get the observed  data EIF, $D^*_{S(t)}(O,P)$,
all we need to do is to replace $dM(u|A,L)$ in the last display with $\frac{dM^{o}(u|A,L)}{G(u|A,L)}$, where $dM^{o}(u|A,L)$ is the observed data martingale given $A$ and $L$. This follows from Section 10.4 in \cite{tsiatis2006semiparametric}
and Lemma A.2 in the Appendix of \cite{lu2008improving}.
Hence,
$$
  D^*_{S(t)}(O,P)=W(t|A,L)-S(t).
$$
We similarly obtain the claimed $D^*_{\delta(t)}(O,P)$ and $D^*_{\xi^{\mathrm{m}}}(O,P)$.
\hfill $\square$
\bigskip

We give here some more details on how the test-statistic $\eqref{mf-test}$ can be motivated using  a one-step estimator of $\xi^{\mathrm{m}}$ applying the one-step estimators of $S_n(t)$ and $\delta_n(t)$. 
Since $\delta_n(t)$ solves the empirical mean of 
$D^*_{\delta(t)}(O,P_n)$ equal to zero,
we see that second term of the empirical mean of $D^*_{\xi^{\mathrm{m}}}(O,P_n)$ cancels. Furthermore, the empirical mean of the first term $D^*_{\xi^{\mathrm{m}}}(O,P_n)$ gives directly $-\int_0^{\tau}\delta_n^2(t)dS_n(t)$ and collecting terms then gives the desired result also using that  $\int_0^{\tau}\{\delta_n(t)-\delta(t)\}^2\{\mu_n(dt)-\mu(dt)\}=o_p(1)$.

\begin{lemma}
\label{Remainder_terms}
The remainder terms corresponding to the one-step estimators $S_n(t)$  and $\delta_n(t)$ are
$$
R_{S(t)}^n=-E\left \{S_n(t|A,L)\int_0^t \left (\frac{S}{S_n}\right)(u|A,L)\left(\frac{G_n-G}{G_n}\right)(u|A,L)d(\Lambda_n-\Lambda)(u|A,L)
\right\}
$$
and 
\begin{align*}
    R_{\delta(t)}^n=&E\left [\{\pi_n(L)-\pi(L)\}\left\{
    \frac{(S_n-S)(t|1,L)}{\pi_n(L)}+\frac{(S_n-S)(t|0,L)}{1-\pi_n(L)}\right\}\right ]\\
    &-E\left \{g_n(A,L)S_n(t|A,L)\int_0^t \left (\frac{S}{S_n}\right)(u|A,L)\left(\frac{G_n-G}{G_n}\right)(u|A,L)d(\Lambda_n-\Lambda)(u|A,L)\right\},
\end{align*}
respectively.
\end{lemma}

\par\medskip
\noindent {\it Proof of Lemma~\ref{Remainder_terms}}

For an estimand $\psi(P)$ the remainder term is given by
$$
R_{\psi}^n=\psi(P_n)-\psi(P)+E\{D^*_{\psi}(O,P_n)\}.
$$
 The key to calculate $E\{D_{S(t)}^*(O,P_n)\}$  and $E\{D_{\delta(t)}^*(O,P_n)\}$ is
$$
E\left\{\frac{dM^{o}_n(u|A,L)}{(S_nG_n)(u|A,L)}|A,L\right\}=-\frac{(SG)(u|A,L)}{(S_nG_n)(u|A,L)}d\{\Lambda_n-\Lambda\}(u|A,L).
$$
The result then follows after some algebra.
\hfill $\square$
\bigskip

The remainder terms reveal the robustness properties of the estimators. Under suitable positivity and integrability conditions, $S_n(t)$ is consistent if either the event-time or censoring model is consistently estimated, whereas $\delta_n(t)$ is consistent if either the event-time models are consistently estimated or both the propensity score and censoring model are consistently estimated.
Moreover, cross-fitting yields asymptotic linearity with the respective efficient influence functions provided that the estimated influence functions converge in $L^2(P)$ and the error products in Lemma~6.1 are $o_P(n^{-1/2})$.

\par\medskip
\noindent {\it Proof of Theorem~\ref{thm:asymp}}

Let
\[
Z_n(t)=n^{1/2}\{\delta_n(t)-\delta(t)\},\qquad
F_{\mu_n}(t)=\mu_n([0,t]),
\qquad
F_\mu(t)=\mu([0,t]).
\]
We wish to establish
\begin{equation}
\label{eq:measure-replacement}
\int_0^\tau Z_n(t)^2\{\mu_n(dt)-\mu(dt)\}=o_p(1).
\end{equation}
For a fixed number of cross-fitting folds, write
\[
Z_n(t)
=
n^{-1/2}\sum_{i=1}^n v_t(O_i)
+
E_n(t)+ n^{1/2} R_n(t),
\]
where $E_n$ is the cross-fitted empirical-process error and
$R_n$ is the weighted average of the fold-specific remainder
terms. We assume that 
\begin{equation}
\label{Cond1_proof1}
\tag{M1}
\,\sup_{t\in[0,\tau]}|n^{1/2}R_n(t)|=o_p(1),\quad \sup_{t\in[0,\tau]}|E_n(t)|=o_p(1)
\end{equation}
so that 
\[
\sup_{t\in[0,\tau]}
\left|
Z_n(t)-n^{-1/2}\sum_{i=1}^n v_t(O_i)
\right|=o_p(1),
\]
Suppose furthermore 
that
\begin{equation}
\label{Cond2_proof1}
\tag{M2}
E\left\{\int_0^\tau v_t(O)^2\mu(dt)\right\}<\infty\quad \text{and}\quad  n^{-1/2}\sum_{i=1}^n v_\cdot(O_i)
\rightsquigarrow Z
\quad\text{in }\ell^\infty([0,\tau]),
\end{equation}
using  $\rightsquigarrow$ to denote convergence in distribution and 
\[
\ell^\infty([0,\tau])
=
\left\{f:[0,\tau]\to\mathbb R:
\|f\|_\infty<\infty\right\}
\]
with $
\|f\|_\infty=\sup_{t\in[0,\tau]}|f(t)|$, and
where $Z$ is a mean-zero Gaussian process with almost surely
continuous sample paths and covariance function
$E\{v_s(O)v_t(O)\}$.
 The latter means that $Z_n$ converges in distribution towards the same limit.
Assume that (M3) $S$ is continuous, $S(\tau)>0$, and
$\|S_n-S\|_\infty=o_p(1)$. Since $\Lambda_n=-\log S_n$,
it follows that
$
\|\Lambda_n-\Lambda\|_\infty=o_p(1).
$
Following \cite{westling2024inference} (Section 3.3), we may 
 enforce monotonicity of the proposed estimator $S_n(t)$ so that $\Lambda_n$ is nondecreasing.
Lemma 1
in Appendix A of \citet{lin2000semiparametric} therefore gives
\[
\|F_{\mu_n}-F_\mu\|_\infty
=
\sup_{t\in[0,\tau]}
\left|
\int_0^t S_n(u)\,d\Lambda_n(u)
-
\int_0^t S(u)\,d\Lambda(u)
\right|
=o_p(1).
\]
Since $F_{\mu_n}$ converges uniformly in probability to the
deterministic function $F_{\mu}$, we have joint convergence
of 
$(Z_n,F_{\mu_n})$
towards $(Z,F_{\mu})$.
The limiting process $Z$ is continuous and $F_{\mu_n}$ is
nondecreasing. Applying the continuity argument of Lemma 1
in Appendix A of \citet{lin2000semiparametric} jointly to the two
integrals gives
\[
\left(
\int_0^\tau Z_n(t)^2\mu_n(dt),
\int_0^\tau Z_n(t)^2\mu(dt)
\right)
\rightsquigarrow
\left(
\int_0^\tau Z(t)^2\mu(dt),
\int_0^\tau Z(t)^2\mu(dt)
\right),
\]
Their difference therefore converges in probability to zero,
which establishes \eqref{eq:measure-replacement}.
Combining \eqref{eq:measure-replacement} with the uniform asymptotic linear expansion and tightness from (M1)–(M2), we obtain, under the null,
\[
\mathrm{mMF}
=nV_n^m+o_p(1)
=nU_n^m+\rho^m+o_p(1).
\]
The last equality follows by separating the diagonal terms, applying the law of large numbers, and using \(U_n^m=o_p(1)\).

Define 
$$
H_{ij}=\int_0^{\tau}v_t(O_i)v_t(O_j)\mu(dt),\quad H_{ij}^n=\int_0^{\tau}v_t^n(O_i)v_t^n(O_j)\mu_n(dt).
$$
\nothere{
By \cite{dehling1994random}, conditionally on the data,
\[
\Omega_n^0=\frac1n\sum_{i\ne j}B_iB_jH_{ij}
\]
converges to the limiting distribution of $nU_n^{\mathrm m}$.
To establish the same result with $H_{ij}$ replaced by
$H_{ij}^n$, it suffices to show that
\[
\frac1{n^2}\sum_{i\ne j}(H_{ij}^n-H_{ij})^2=o_p(1),
\]
since, by symmetry,
\[
E_B\left[
\left\{\frac1n\sum_{i\ne j}B_iB_j(H_{ij}^n-H_{ij})\right\}^2
\,\middle|\,\mathcal D_n
\right]
=\frac2{n^2}\sum_{i\ne j}(H_{ij}^n-H_{ij})^2.
\]

Write $e_i(t)=v_t^n(O_i)-v_t(O_i)$ and define
\[
a_n=\frac1n\sum_i\|e_i\|_\mu^2,\qquad
b_n=\frac1n\sum_i\|v_\cdot(O_i)\|_\mu^2,\qquad
c_n=\frac1n\sum_i\|v_\cdot^n(O_i)\|_{\mathrm{BV}}^2,
\]
where $\|\cdot\|_\mu$ denotes the $L_2(\mu)$ norm, and, 
for a function $f:[0,\tau]\to\mathbb R$,
 $\|f\|_{\mathrm{BV}}
  =\|f\|_\infty+\operatorname{TV}_{[0,\tau]}(f)$,
with $\|f\|_\infty=\sup_{t\in[0,\tau]}|f(t)|$ and
\[
\operatorname{TV}_{[0,\tau]}(f)
=
\sup_{0=t_0<\cdots<t_m=\tau}
\sum_{j=1}^{m}|f(t_j)-f(t_{j-1})|,
\]
where the supremum is taken over all finite partitions of $[0,\tau]$. Suppose that $a_n=o_p(1)$, $b_n=O_p(1)$,
$c_n=O_p(1)$, and
\[
D_n=\sup_{t\in[0,\tau]}
|(\mu_n-\mu)([0,t])|=o_p(1).
\]
Decomposing
\[
H_{ij}^n-H_{ij}
=
\int_0^\tau
\{v_t^n(O_i)v_t^n(O_j)-v_t(O_i)v_t(O_j)\}\mu(dt)
+
\int_0^\tau v_t^n(O_i)v_t^n(O_j)(\mu_n-\mu)(dt),
\]
Cauchy-Schwarz and integration by parts yield
\[
\frac1{n^2}\sum_{i\ne j}(H_{ij}^n-H_{ij})^2
\le
6(2a_nb_n+a_n^2)+2D_n^2c_n^2
=o_p(1).
\]
This establishes the validity of the estimated-kernel
multiplier procedure.
}
It then follows from \cite{dehling1994random}, conditional on data, that 
$$
\Omega_n^0=\frac{1}{n}\sum_{i\neq j} B_iB_jH_{ij}
$$
converges to the limiting distribution of \(nU_n^m\), where $B_1\ldots B_n$ are i.i.d. standard normals.
If further, 
\begin{equation}
\label{Proof_cond}
    n^{-2}\sum_{i\neq j}\Gamma_{ij}^2=o_p(1),
\end{equation}
where $\Gamma_{ij}=H_{ij}^n-H_{ij}$,
we can then conclude that 
$$
\hat\Omega_n^0=\frac{1}{n}\sum_{i\neq j} B_iB_jH^n_{ij} 
$$
also converges to the same limit distribution.
This follows from a (conditional on data) Chebyshev argument:
$$
P(|\hat\Omega_n^0-\Omega_n^0|>\epsilon|Data)\leq\frac{2}{\epsilon^2n^2}\sum_{i\neq j}\Gamma_{ij}^2
$$
since 
$$
E\{(\hat\Omega_n^0-\Omega_n^0)^2| Data\}=\frac{2}{n^2}\sum_{i\neq j}\Gamma_{ij}^2.
$$
We now argue that \eqref{Proof_cond} is fulfilled.
Write
$$
\Gamma_{ij}=\Gamma_{ij}^v+\Gamma_{ij}^{\mu},
$$
where 
\begin{align*}
    \Gamma_{ij}^v&=\int_0^{\tau}\{v_t^n(O_i)v_t^n(O_j)-
v_t(O_i)v_t(O_j)\}\mu(dt),\\
\Gamma_{ij}^{\mu}&=\int_0^{\tau}v_t^n(O_i)v_t^n(O_j)\{\mu_n(dt)-\mu(dt)\}.
\end{align*}

Write \(v_i=v_\cdot(O_i)\), \(v_i^n=v_\cdot^n(O_i)\), and let
\(\|\cdot\|_\mu\) denote the \(L^2(\mu)\) norm. Define
\[
a_n=\frac1n\sum_i\|v_i^n-v_i\|_\mu^2,\qquad
b_n=\frac1n\sum_i\|v_i\|_\mu^2.
\]
Assume that, for each fold \(k\),
\[
E\!\left[\|v_\cdot^n(O)-v_\cdot(O)\|_\mu^2
  \mid \mathcal F^{-k}\right]=o_p(1),
\tag{M4}
\]
where \(v_\cdot^n\) is trained on the complement of fold \(k\)
and \(O\) is a validation observation. By conditional Markov's
inequality applied within each of the finitely many folds,
\(a_n=o_p(1)\). Also, \(b_n=\rho^m+o_p(1)\) by the same law
of large numbers used for the diagonal terms above.
Expanding the product and applying Cauchy--Schwarz gives
\[
\frac1{n^2}\sum_{i\ne j}(\Gamma_{ij}^v)^2
\le 3(2a_nb_n+a_n^2)=o_p(1).
\]

For the measure term, recall that
\(D_n=\|F_{\mu_n}-F_\mu\|_\infty=o_p(1)\).
Let \(\|f\|_{\mathrm{BV}}=\|f\|_\infty+
\mathrm{TV}_{[0,\tau]}(f)\), where
\[
\mathrm{TV}_{[0,\tau]}(f)
=\sup_{0=t_0<\cdots<t_m=\tau}
\sum_{j=1}^{m}|f(t_j)-f(t_{j-1})|,
\]
and the supremum is taken over all finite partitions of \([0,\tau]\).
Further, assume
\[
\frac1n\sum_i\|v_i^n\|_{\mathrm{BV}}^2=O_p(1).
\tag{M5}
\]
Integration by parts and the product bound for the BV norm give
\[
|\Gamma_{ij}^{\mu}|
\le D_n\|v_i^nv_j^n\|_{\mathrm{BV}}
\le D_n\|v_i^n\|_{\mathrm{BV}}\|v_j^n\|_{\mathrm{BV}}.
\]
Consequently,
\[
\frac1{n^2}\sum_{i\ne j}(\Gamma_{ij}^{\mu})^2
\le D_n^2\left(\frac1n\sum_i\|v_i^n\|_{\mathrm{BV}}^2\right)^2
=o_p(1).
\]
Together, these bounds establish \eqref{Proof_cond} and complete the proof.
\hfill $\square$

\smallskip
\noindent {\it Calculation of $D^*_{\theta_t^K(\cdot)}(O,P)$,
$D^*_{\|
\theta_t^K\|_{\mathcal H}^2}(O,P)$ and of $D^*_{\psi}(O,P)$
and corresponding one-step estimators.}

Let $Z$ denote full data, i.e., no censoring.
Using the tips and tricks of \cite{kennedy2022semiparametric}, it follows that 
\begin{align*}
    D^*_{\theta_t^K(\cdot)}(Z,P)=&K(\cdot,L)\theta_t(L)-\theta_t^K(\cdot)+K(\cdot,L)\bigl [A-E(A|L)\\
    &-\frac{I(T>t)}{S(t|L)}\{A-E(A|T>t,L)\}\bigr ].
\end{align*}
Furthermore,
$$
I(T>t)-S(t|A,L)=-S(t|A,L)\tilde M(t|A,L)
$$
and, when going from full data to censored data, we just need to replace $dM(\cdot|A,L)$ with
$\frac{dM^{o}(\cdot|A,L)}{G(\cdot|A,L)}$ giving the desired result that $ D^*_{\theta_t^K(\cdot)}(O,P)=\beta_t^{o}(O)K(\cdot,L)-\theta_t^K(\cdot)$.

We can write 
$$
\|
\theta_t^K\|_{\mathcal H}^2=\int \theta_t^K(l)\theta_t(l)f_L(l)\, dl,
$$
which leads to 
\begin{align*}
    D^*_{\|
\theta_t^K\|_{\mathcal H}^2}(O,P)&=\theta_t^K(L)\theta_t(L)-\|
\theta_t^K\|_{\mathcal H}^2+\beta_t^{o}(O)\theta_t^K(L)-\|
\theta_t^K\|_{\mathcal H}^2+\alpha_t^{o}(O)\theta_t^K(L)\\
&=2\left\{\theta_t^K(L)\beta_t^{o}(O)-\|
\theta_t^K\|_{\mathcal H}^2\right\}
\end{align*}
leading to its corresponding one-step estimator
$$
n^{-1}\sum_i\theta_{tn}^K(L_i)\beta_{tn}^{o}(O_i)=n^{-2}\sum_{i,j}K(L_i,L_j)\beta_{tn}^{o}(O_i)\beta_{tn}^{o}(O_j).
$$
Furthermore,
$$
D^*_{\psi}(O,P)=-\int_0^{\tau}\|
\theta_t^K\|_{\mathcal H}^2dW(t|A,L)-\psi+2\int_0^{\tau}\left\{\theta_t^K(L)\beta_t^{o}(O)-\|
\theta_t^K\|_{\mathcal H}^2\right\}f_T(t)\, dt
$$
When forming the one-step estimator we see that the second term of the empirical mean of $D^*_{\psi}(O,P_n)$ cancels giving 
$$
\hat\psi=-\int_0^{\tau}\widehat{\|
\theta_t^K\|}_{\mathcal H}^2dS_n(t),
$$
where $\widehat{\|
\theta_t^K\|}_{\mathcal H}^2$ denotes the one-step estimator of $\|
\theta_t^K\|_{\mathcal H}^2$.
\hfill $\square$
\medskip

{\it Proof of Theorem \ref{thm_NR:asymp}}
\vspace{-0.4cm}

Throughout, the number of cross-fitting folds
is fixed.
All conditions, (C1)-(C6), given below, are understood under $H_0^{\mathrm c}$.
\begin{enumerate}
\item[(C1)]
The RKHS $\mathcal H$ is separable, 
and
$
\sup_{l\in\mathcal L}K(l,l)\leq\kappa^2<\infty,
$
which is the case for the Gaussian kernel that we applied in the numerical examples. Also,
\[
E\left\{
\int_0^\tau \{\alpha_t^o(O)\}^2\mu(dt)
\right\}<\infty.
\]
\end{enumerate}
Let $K_i=K(\cdot,L_i)$ and $\mu(dt)=S(t)d\Lambda(dt)$ and write
$$
\theta_{tn}^K-\theta_t^K=G_{tn}+R_{tn},
$$
where 
$
G_{tn}=\mathbb{P}_nD^*_{\theta_t^K(\cdot)}(O,P)
$
and $R_{tn}$ is a remainder. 
Decompose $R_{tn}=E_{tn}+\mathcal R_{tn}$, where $E_{tn}$ is the
cross-fitted empirical-process error and $\mathcal R_{tn}$
is the weighted average of the fold-specific
second-order remainder terms.
Under the null, $\theta_t(L)=0$ a.s., so $\theta_t^K=0$ and $\beta_t^{o}=\alpha_t^{o}$.
Hence,
$
G_{tn}=\mathbb{P}_nK\alpha_t^{o}(O).
$
\begin{enumerate}\item[(C2)]
We have
$
\|E_n\|_{\mu,\mathcal H}=o_p(n^{-1/2})$,
where $
\|f\|_{\mu,\mathcal H}^2
=
\int_0^\tau\|f_t\|_{\mathcal H}^2\mu(dt).
$
\end{enumerate}
By the bilinearity and the reproducing property $\left\langle K_i,K_j\right\rangle_{\mathcal H}=K(L_i,L_j)$ and therefore
$$
|| G_{tn}||_{\mathcal H}^2=\frac{1}{n^2}\sum_{i,j}K(L_i,L_j)\alpha_t^{o}(O_i)\alpha_t^{o}(O_j).
$$
Consequently,
$$
n\int|| G_{tn}||_{\mathcal H}^2\mu(dt)=nV_n.
$$
By Cauchy-Schwarz,
\begin{equation}
\label{cross-term}
    |\; n||\hat\theta_t^K-\theta_t^K||_{\mu,{\mathcal H}}^2-n||G_{tn}||_{\mu,{\mathcal H}}^2\; |\leq 2n||G_{tn}||_{\mu,{\mathcal H}}||R_{tn}||_{\mu,{\mathcal H}}+n||R_{tn}||_{\mu,{\mathcal H}}^2.
\end{equation}
Under the null, the influence function has mean zero.
By independence and (C1),
\[
E\{\|G_n\|_{\mu,\mathcal H}^2\}
=
\frac1n
E\left[
K(L,L)\int_0^\tau\{\alpha_t^o(O)\}^2\mu(dt)
\right]
=
\frac{\rho}{n},
\]
so $\|G_n\|_{\mu,\mathcal H}=O_p(n^{-1/2})$.
The right-hand side of \eqref{cross-term} is therefore  $o_P(1)$ if $||R_{tn}||_{\mu,{\mathcal H}}=o_P(n^{-1/2}).$  Condition (C2) controls the empirical-process
error. We next derive sufficient conditions for the
second-order remainder.
We let $Q$ denote any probability-measure such as $P_n$ by which we mean the estimated DGP $P$ where we have used the needed working models. Let
$$
m_Q(t,L)=\pi_Q(L)S_Q(t|1,L)+\{1-\pi_Q(L)\}S_Q(t|0,L),\quad r_Q(t,L)=\frac{\pi_Q(L)S_Q(t|1,L)}{m_Q(t,L)}
$$
and 
$$
\Theta_{Q,t}=S_Q(t|A,L)\{1-\tilde M_Q^{o}(t|A,L)\}, \quad  e_{Q,a}(t,L)=E\{\Theta_{Q,t}|A=a,L\}-S(t|a,L).
$$
\begin{enumerate}
\item[(C3)]
For each fold, the fitted nuisance functions define a law
$Q$ satisfying
\[
\inf_{t\in[0,\tau]}m_Q(t,L)\geq c>0
\quad\text{almost surely},
\]
with probability tending to one. Furthermore,
\[
\left\{
\int_0^\tau
\|m_Q(t,\cdot)-S(t|\cdot)\|_2^2
\|\pi-r_Q(t,\cdot)\|_2^2
\mu(dt)
\right\}^{1/2}
=o_p(n^{-1/2}),
\]
and
\[
\sum_{a=0}^1
\left\{
\int_0^\tau
\left[E\{|e_{Q,a}(t,L)|\}\right]^2
\mu(dt)
\right\}^{1/2}
=o_p(n^{-1/2}).
\]
\end{enumerate}
The remainder term tied to the one-step estimator of $\theta_t^K$ is, under the null,
\begin{align*}
  {\cal R}_t=&\theta_t^K(Q)-\theta_t^K(P)+E\{D^*_{\theta_t^K}(O,Q)\}  \\
  =&\theta_t^K(Q)-\theta_t^K(P)+E\{K(\cdot,L)\beta^{o}_{tQ}(O)-\theta_t^K(Q)\}\\
  =&E\{K(\cdot,L)E\{\beta^{o}_{tQ}(O)|L\}\}.
\end{align*}
We can write
$$
\beta^{o}_{tQ}(O)=\{A-r_Q(t,L)\}\left\{1-\frac{\Theta_{Q,t}}{m_Q(t,L)}\right\}
$$
implying
\begin{align*}
E\{\beta^{o}_{tQ}(O)|L\}=&\frac{m_Q(t,L)-S(t|L)}{m_Q(t,L)}\{\pi(L)
-r_Q(t,L)\}\\
&-m_Q^{-1}(t,L)\sum_{a=0}^1P(A=a|L)\{a-r_Q(t,L)\}e_{Q,a}(t,L).
\end{align*}
We can further expand $e_{Q,a}(t,L)$  as
\[
e_{Q,a}(t,L)=
\int_0^t
\frac{S_Q(t\mid a,L)}{S_Q(u\mid a,L)}S(u\mid a,L)
\left\{\frac{G(u\mid a,L)}{G_Q(u\mid a,L)}-1\right\}
\{d\Lambda_Q(u\mid a,L)-d\Lambda(u\mid a,L)\}.
\]
using 
\[
E_P\{dM_Q^o(u)\mid A=a,L\}
=S(u\mid a,L)G(u\mid a,L)
 \{d\Lambda(u\mid a,L)-d\Lambda_Q(u\mid a,L)\}.
\]

By the triangle inequality and  Cauchy–Schwarz we then obtain
 (using \(\|\cdot\|_2\) for \(L^2(P_L)\)),
\[
\|\mathcal R_t(Q,P)\|_{\mathcal H}
\le \frac{\kappa}{c}
\left[
\|m_Q(t,\cdot)-S(t|\cdot)\|_2
\|\pi-r_Q(t,\cdot)\|_2
+\sum_{a=0}^1 E_P|e_{Q,a}(t,L)|
\right].
\]
\nothere{
Integrating gives us the needed conditions
\begin{align}
\label{Cond1_proof2}
\left\{\int_0^\tau
  \|m_Q(t,\cdot)-s(t,\cdot)\|_2^2
  \|\pi-r_Q(t,\cdot)\|_2^2\,\mu(dt)\right\}^{1/2}
 &=o_P(n^{-1/2}),\\
\label{Cond2_proof2}
\sum_{a=0}^1
\left\{\int_0^\tau
  [E_P|e_{Q,a}(t,L)|]^2\,\mu(dt)\right\}^{1/2}
 &=o_P(n^{-1/2}).
\end{align}
}
Conditions (C2)-(C3) imply that
$\|R_n\|_{\mu,\mathcal H}=o_p(n^{-1/2})$.
Consequently,
\[
n\int_0^\tau
\|\widehat\theta_t^K\|_{\mathcal H}^2\mu(dt)
=
nV_n+o_p(1).
\]
\begin{enumerate}
\item[(C4)]
The estimated measure $\mu_n$ is nonnegative, and 
$
\sup_{t\in[0,\tau]}
|\mu_n([0,t])-\mu([0,t])|=o_p(1).
$
Moreover, the scalar process
$
Q_n(t)=n\|\widehat\theta_t^K\|_{\mathcal H}^2
$
converges weakly in $\ell^\infty([0,\tau])$ to a process
with almost surely continuous sample paths.
\end{enumerate}
By (C4) and the continuity argument of Lemma~1 in
Appendix~A of Lin et al.\ (2000),
\[
n\int_0^\tau
\|\widehat\theta_t^K\|_{\mathcal H}^2
\{\mu_n(dt)-\mu(dt)\}
=o_p(1).
\]
Hence,
$
\mathrm{cMF}
=
nV_n+o_p(1)
=
nU_n+\rho+o_p(1),
$
\begin{enumerate}
\item[(C5)]
For each fold $k$,
\[
E\left[
\int_0^\tau
\{\widehat\beta_t^{o,-k}(O)-\alpha_t^o(O)\}^2
\mu(dt)
\,\middle|\,F^{-k}
\right]=o_p(1),
\]
where $F^{-k}$ is the training sample,
$\widehat\beta^{o,-k}$ is fitted using that sample,
and $O$ is an independent observation from $P$.
\item[(C6)]
The fitted paths $t\mapsto\beta_{tn}^o(O_i)$ are
right-continuous and of bounded variation, and
\[
\frac1n\sum_{i=1}^n
\|\beta_{\cdot n}^o(O_i)\|_{\mathrm{BV}}^2
=O_p(1),
\]

\end{enumerate}
Under (C1), (C4)-(C6), the argument used in the proof
of Theorem 2.2 gives
\[
\frac1{n^2}\sum_{i\ne j}
\{H_n(O_i,O_j)-H(O_i,O_j)\}^2=o_p(1).
\]
The same conditional second-moment argument therefore
establishes consistency of the estimated-kernel
multiplier procedure.
\hfill $\square$

\clearpage

\pagenumbering{arabic}  
\pagestyle{headings}
$\mbox{}$

\section*{Supplementary Materials}

Consider the estimand 
$$
\tilde \xi^{c}(P)=E\left [\int_0^{\tau}\theta_t^2(L)f_{T|L}(t|L)\, dt\right ],
$$
which averages with respect to the conditional event time distribution. 
Motivated by this conditional weighting, we consider the
following alternative kernel-based functional, which vanishes
under the conditional null:
\begin{align*}
    \psi^{c}&= 
0.5\iint K(l_1,l_2)
\int_0^{\tau}\theta_t(l_1)
\theta_t(l_2)
\{f(t|l_1)+f(t|l_2)\}dt
f_L(l_1)
f_L(l_2)
\,dl_1\,dl_2\\
&=\int_0^{\tau}\left\langle
(\theta_tf_t)^K,\theta_t^K
\right\rangle_{\mathcal H}\, dt,
\end{align*}
where 
$$
(\theta_tf_t)^K(\cdot)=\int K(\cdot,l)\theta_t(l)f(t|l)f(l) dl.
$$
Since
$$
D^*_{(\theta_tf_t)^K(\cdot)dt}(O,P)=D^{\dagger}_{(\theta_tf_t)^K(\cdot)dt}(O,P)
-(\theta_tf_t)^K(\cdot),
$$
where 
\begin{align*}
D^{\dagger}_{(\theta_tf_t)^K(\cdot)dt}(O,P)=
&K(\cdot,L)\beta_t^o(O)S(t| L)d\Lambda(t| L)+K(\cdot,L)\theta_t(L)\biggl [
\frac{dM^{o}(t|A,L)}{G(t|A,L)}\\
&+\{1-\tilde M^{o}(t|A,L)\}S(t|A,L)d\Lambda(t|A,L)-S(t|L)d\Lambda(t|L)\biggr ],
\end{align*}
we get the corresponding one-step estimator
$$
\widehat{(\theta_tf_t)}^K(\cdot)=\mathbb{P}_nD^{\dagger}_{(\theta_tf_t)^K(\cdot)dt}(O,P_n).
$$
Using the one-step estimators of   $(\theta_tf_t)^K(\cdot)$ and $\theta_t^K(\cdot)$, followed by symmetrization, we propose the estimator
\begin{align*}
\hat{\psi}^{c}
={}&
\frac{1}{2n^2}\sum_{i,j} K(L_i,L_j)
\int_0^\tau
\beta_{tn}^{o}(O_i)\beta_{tn}^{o}(O_j)
\Bigl\{
    S_n(t\mid L_i)\,d\Lambda_n(t\mid L_i)
    +
    S_n(t\mid L_j)\,d\Lambda_n(t\mid L_j)
\Bigr\}
\\
&
+\frac{1}{2n^2}\sum_{i,j} K(L_i,L_j)
\int_0^\tau
\Bigl[
\beta_{tn}^{o}(O_i)\theta_{tn}(L_j)
\Bigl\{\frac{dM_n^o(t\mid A_j,L_j)}{G_n(t\mid A_j,L_j)}
\\
&\hspace{8mm}
    +
    \bigl\{1-\tilde{M}_n^{o}(t\mid A_j,L_j)\bigr\}
    S_n(t\mid A_j,L_j)\,
    d\Lambda_n(t\mid A_j,L_j)
    -
    S_n(t\mid L_j)\,d\Lambda_n(t\mid L_j)
\Bigr\}
\\
&\hspace{8mm}
+
\beta_{tn}^{o}(O_j)\theta_{tn}(L_i)
\Bigl\{
    \frac{dM_n^o(t\mid A_i,L_i)}{G_n(t\mid A_i,L_i)}
\\
&\hspace{8mm}
    +
    \bigl\{1-\tilde{M}_n^{o}(t\mid A_i,L_i)\bigr\}
    S_n(t\mid A_i,L_i)\,
    d\Lambda_n(t\mid A_i,L_i)
    -
    S_n(t\mid L_i)\,d\Lambda_n(t\mid L_i)
\Bigr\}
\Bigr].
\end{align*}

\end{document}